\documentclass[submission,copyright,creativecommons]{eptcs}
\providecommand{\event}{ACL2 2026} 

\usepackage{iftex}
\usepackage{graphicx}
\usepackage{amssymb}
\usepackage{amsmath}
\usepackage{amsfonts}
\usepackage{mathtools}
\usepackage{amsthm}

\newenvironment{nalign}{
    \begin{equation}
    \begin{aligned}
}{
    \end{aligned}
    \end{equation}
    \ignorespacesafterend
}

\usepackage{xcolor}
\definecolor{greytext}{gray}{0.5}

\usepackage{listings}

\lstdefinestyle{racket}{
  language=Lisp,
  keywords={}
}

\lstdefinestyle{racket-math}{
  style=racket,
  mathescape=true
}

\newcommand{\mathttdollar}{\mbox{\textdollar}}
\newcommand{\eg}{e.g.,\ }	
\newcommand{\ie}{i.e.,\ }	

\ifpdf
  \usepackage{underscore}         
  \usepackage[T1]{fontenc}        
\else
  \usepackage{breakurl}           
\fi

\title{Smtlink 3: Rewrite-driven Compilation to \textsc{smt-lib}}
\author{Christopher K. Chen \quad Mark R. Greenstreet \quad Margo I. Seltzer
\institute{Department of Computer Science\\
  The University of British Columbia\\
  Vancouver, Canada}
\email{cchen@nougat.org \quad mrg@cs.ubc.ca \quad mseltzer@cs.ubc.ca}
}

\newcommand{\titlerunning}{Smtlink 3}
\newcommand{\authorrunning}{C.K. Chen, M.R. Greenstreet \& M.I. Seltzer}

\hypersetup{
  bookmarksnumbered,
  pdftitle    = {\titlerunning},
  pdfauthor   = {\authorrunning},
  pdfsubject  = {EPTCS},               
}

\begin{document}
\maketitle

\begin{abstract}
  There is a long history of integration between the \textsc{acl2} theorem prover and satisfiability modulo theories (\textsc{smt}) solvers.
  While both systems operate over first-order logic, translating between their languages requires careful consideration of their differing semantics and typing disciplines.
  Many projects have taken an \textit{ad hoc} approach to translation, validating the results through proof reconstruction.
  Another approach is to write a compiler and verify it, but this poses a substantial proof burden.
  In this paper, we present Smtlink 3, which uses the \textsc{acl2} rewriter to infer types and translate proof terms by applying known theorems.
  We show a substantial reduction in complexity and trusted code compared to previous versions of Smtlink.
\end{abstract}

\section{Introduction}

\textsc{acl2} has a rich tradition of integration with external decision procedures; these include symbolic evaluation efforts, reasoning support for sub-theories, and general-purpose integrations with external solvers.

Smtlink is an \textsc{acl2} book for discharging proof goals with \textsc{smt} solvers, using the solver's decision procedures for theories that are challenging for \textsc{acl2}, such as nonlinear real arithmetic.
Smtlink 2.0 \cite{Peng:2018} is structured as a multi-pass compiler, with \emph{verified} clause processors on the frontend and a trusted clause processor targetting the \textsc{z3} Python \textsc{api}.

The trusted base in Smtlink 2.0, while carefully-written, exposes the user to errors in translation, either by bugs in Smtlink or by unaccounted-for semantic gaps between the semantics of \textsc{acl2}, \textsc{smt} theory, and Python.
Unlike most interactive theorem prover/\textsc{smt} solver integrations such as Sledgehammer for Isabelle/\textsc{hol} and Coq\textsc{smt}, one of Smtlink's design goals was to support automatic, non-trivial translation of expressions not directly expressible in an underlying \textsc{smt} theory, for instance, by supporting \textsc{fty}-defined types and a translation from alists to \textsc{smt} arrays.
Unfortunately, these non-trivial trusted components, which include hard-coded translation logic, have made it difficult to extend Smtlink.
Additionally, while \textsc{acl2} facilities such as meta-extract allow reflection on the currently logical world from a verified clause processor, the problem of verifying non-trivial formula translations poses a substantial proof burden.

We describe Smtlink 3, a compiler that uses the \textsc{acl2} rewriter to normalize \textsc{acl2} proof goals to a quantifier-free subset of \textsc{smt-lib}.
Initially, we wanted the rewriter to apply rewrite rules between the functions existent in the goal term and constrained functions that model an \textsc{smt} theory, such as real arithmetic.
After successful trials using the \texttt{rewrite\$} interface, we expanded its use to type inference and goal simplification before the \textsc{smt-lib}  backend.
Using the rewriter for type inference allows us to bring the \textsc{acl2} prover's reasoning capabilities to bear on the task.
Our implementation of type inference, term rewriting, and simplification have reduced the complexity of Smtlink and made it possible to integrate user-provided translation theories using existing, idiomatic \textsc{acl2} rewrite rules.
Such user-provided theories, \ie collections of rewrite rules, make Smtlink 3 readily extensible; thus many features such as \textsc{fty} support that were hard-coded in Smtlink 2 can be handled by constructing an appropriate translation theory.
Additionally, by targetting the \textsc{smt-lib} query language, Smtlink can now use any supporting \textsc{smt} solver while removing Python from the trusted computing base.

\section{Background}

The original Smtlink \cite{Peng:2015} translated \textsc{acl2} formulas to the \textsc{z3} Python \textsc{api} using trusted clause processors.
The Smtlink frontend simplifies the proof goal, \eg by function expansion, while the backend emits a Python file for \textsc{z3} to consume.
Because Smtlink consists of trusted clause processors, it uses the \textsc{acl2} prover to validate the output of the frontend \emph{a posterori}.
For example, if goal $A$ is transformed by the frontend to $A'$ a new subgoal, $A' \implies A$, is added from the prover to show that the frontend was \emph{validity preserving}.

Smtlink 2.0 \cite{Peng:2018} shifts from a trusted frontend-backend architecture to a multi-pass approach, where the frontend is decomposed into smaller, \emph{verified} clause processors.
Smtlink 2.0 also adds support for the \textsc{fty} \cite{ACL2-Fty:2025} \textsc{adt} library, to translate \textsc{fty} datatype definitions into their \textsc{smt} equivalents.
Like Smtlink, Smtlink 2.0 only supports the \textsc{z3} Python \textsc{api}.

Work began to add type inference and verified translation \cite{Peng:2020} to Smtlink 2.0, using the meta-extract facility to allow the clause processor to exploit returns theorems for type inference and rewrite rules for translation.
We resumed that work and it evolved into Smtlink 3.

While all these efforts showed the power and efficiency of a verified clause processor frontend to \textsc{z3}, our focus is on simplifying Smtlink, improving its extensibility through user-provided translation theories, reducing the trusted computing base, and moving from the \textsc{z3} Python \textsc{api} to \textsc{smt-lib}.

\section{Related work}

Both Isabelle/\textsc{hol}'s \textsc{smt} tactic \cite{Bohme:2008, Bohme:2010} and Rocq's \textsc{smtc}oq tactic \cite{Ekici:2017} provide mechanisms to discharge proof goals using an \textsc{smt} solver.
Both efforts concern foundational provers, \eg those built around a small kernel, so both focus on \emph{proof reconstruction}: translating the \textsc{smt} solver's proof into a resolution proof in the kernel.
Both tactics' backend translators to \textsc{smt-lib} are unverified, because proof reconstruction removes the requirement to trust the \textsc{smt} solver.
Unfortunately, proof reconstruction is not always possible, for example, when a solver proof contains a ``theory lemma'', a meta proof rule that represents a fact from the theory solver the host system is unable to prove independently.
Additionally, both efforts' translation facilities are limited: the proof goals are expected to be \textsc{smt}-expressible.
Smtlink 3 differs from these efforts by focusing on automation for proof goals not directly expressible in the theory of the \textsc{smt} solver.
We leave proof reconstruction for future work.

Another alternative use of \textsc{smt} solvers is as \emph{hammers}: fast boolean and equality reasoning machines that identify relevant facts from a theorem prover's universe of theorems.
Rather than use heuristics to select which rules to apply, \textsc{itp}s such as Isabelle/\textsc{hol}, Rocq, and Lean have settled on the use of hammers, named after the first, Isabelle/\textsc{hol}'s Sledgehammer \cite{Blanchette:2011a}.
Sledgehammer operates on an ensemble approach, using \textsc{smt} solvers such as \textsc{cvc4} and first-order \textsc{atp}s such as Vampire \cite{Riazanov:2002} and E \cite{Schulz:2004} in parallel.
Here external solvers are used as ``lemma filters'', and not for augmenting host system theory reasoning capabilities, as in Smtlink.
The Sledgehammer approach has proven successful because it augments Isabelle/\textsc{hol}'s limited automation facilities; indeed, the tool allows the user to select from three rule-matching heuristics to populate the initial set of facts given to the provers \cite{Paulson:2010}.
Because \textsc{acl2} is an automated prover with existing induction and rewrite heuristics, the hammer approach would be redundant.

\subsection{Decision procedure integrations in \textsc{acl2}}

The first related area in \textsc{acl2} are decision procedure integrations such as \textsc{acl2}-\textsc{uclid} \cite{Manolios:2005}, \textsc{acl2}-\textsc{smt} \cite{Srinivasan:2007}, \textsc{sulfa} \cite{Reeber:2006}, \textsc{gl} \cite{Swords:2011}, and Lisp-\textsc{z3} \cite{Walter:2025}.
The first four target decidable subsets of the \textsc{acl2} logic:
\begin{enumerate}
  \item{\textsc{acl2}-\textsc{uclid} \cite{Manolios:2005}: \textsc{clu}, where counter arithmetic refers to peano-style increment/decrement.}
  \item{\textsc{acl2}-\textsc{smt} \cite{Srinivasan:2007}: \textsc{auflia} from \textsc{smt-lib}: Formulas over the theory of linear integer arithmetic and arrays extended with free sort and function symbols but restricted to arrays with integer indices and values \cite{Barrett:2016}.}
  \item{\textsc{sulfa} \cite{Reeber:2006}: the subclass of unrollable list formulas in \textsc{acl2}, where all non-list arguments to functions are constant.}
  \item{\textsc{gl} \cite{Swords:2011}: The finite subset of \textsc{acl2}, \eg terms over booleans, bitvectors, etc.}
\end{enumerate}

Only \textsc{acl2}-\textsc{smt} targets \textsc{smt-lib}, although \textsc{uclid} is considered an early example of an eager \textsc{smt} solver.
\textsc{sulfa} uses a \textsc{sat} solver, while \textsc{gl} can use either an internal \textsc{bdd} procedure or an external \textsc{sat} solver.
In terms of soundness, all except \textsc{gl} trust the external decision procedure; \textsc{gl} in \textsc{sat} mode can reconstruct proofs from the solver.

Like Smtlink, \textsc{acl2}-\textsc{uclid}, \textsc{acl2}-\textsc{smt}, and \textsc{sulfa} apply transformations to the proof goal in the manner of a compiler or static analyzer before calling the decision procedure.
\textsc{gl} uses symbolic execution to yield a verification condition, much like Rosette \cite{Torlak:2014}.

Lisp-\textsc{z3} \cite{Walter:2025}focuses on a different problem: providing a high-performance \textsc{smt-lib} interface to the \textsc{z3} \textsc{smt} solver usable from Common Lisp, including \textsc{acl2}.
Here the focus is on a useful and efficient foreign function interface between Common Lisp and the \textsc{z3} \textsc{c} \textsc{api}.
Using Lisp-\textsc{z3}, a user can interact with the solver statefully, adding and removing assertions using \textsc{smt-lib} as a command language.
Depending on the circumstances, Smtlink could benefit from a high-performance solver interface like Lisp-\textsc{z3}.

Our work focuses on extensible, automatic translation of proof goals to \textsc{smt-lib}, where the target language is specified using \textsc{acl2} constrained functions, because this allows us to succinctly and precisely define our understanding of the \texttt{smt-lib} semantics.

\subsection{Specification inference and stepwise refinement frameworks}

Axe \cite{Smith:2008} and \textsc{apt} \cite{Coglio:2017, Coglio:2020, APT:2026} transform programs and apply some of the same techniques we explore in Smtlink, namely automatic, verified lifting.
The main differences revolve around their objects and the relations they prove and preserve.

Axe is a toolkit to prove the functional equivalence of some machine code to some local specification, \eg that some \textsc{jvm} bytecode implements a cryptographic algorithm.
It works via symbolic execution to lift a program to a logical object in \textsc{acl2}, followed by transformations and equivalence checking against an existing specification.
Transformations are handled by the \emph{axe rewriter}, which operates over graph structures.
Equivalence checking uses the \textsc{stp} \cite{Ganesh:2007} \textsc{smt} solver.
The Axe rewriter and \textsc{stp} interface are implemented using trusted clause processors.
In contrast, the only trusted component in Smtlink 3 is the \textsc{smt} solver interface.

\textsc{Apt} is a flexible toolkit for generating new \textsc{acl2} functions given known isomorphisms.
For instance for function $f: A \rightarrow B$, if isomorphisms $A \simeq A'$ and $B \simeq B'$ can be shown, \textsc{apt} can generate a function $f': A' \rightarrow B'$.
In addition to specification inference, \textsc{apt} can also use isomorphisms to transform specifications to implementations using stepwise refinement.
Because \textsc{apt} verifies isomorphisms, which are a very strong correspondence, it could be used to build translation theories for use by Smtlink.
Our work addresses this problem differently, transforming proof goals, not function definitions.

\section{Design}

\begin{figure}[p]
  \centering
  \includegraphics[height=0.90\textheight, keepaspectratio]{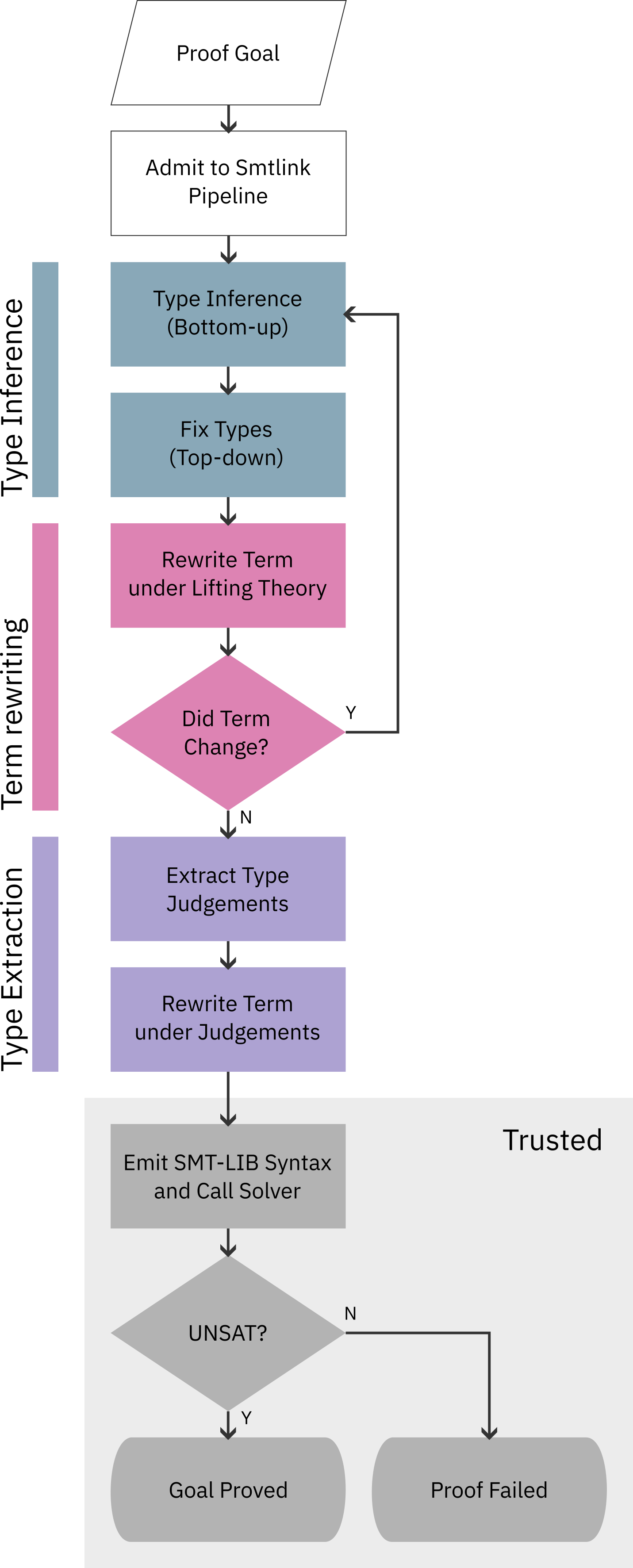}
  \caption{Smtlink 3 clause processor architecture.}
  \label{fig:smtlink3}
\end{figure}

At the highest level, Smtlink is a partial function from the set of \textsc{acl2} terms to a subset of \textsc{smt-lib} \emph{expressible} terms.
\begin{displaymath}
  S: T_{ACL2} \rightharpoonup T_{SMT}, T_{SMT} \subseteq T_{ACL2}
\end{displaymath}
Where $S$ is \emph{validity-preserving}:
\begin{displaymath}
  \forall t \in T_{ACL2}. S(t) \implies t.
\end{displaymath}
Validity-preservation is also the property of a valid clause processor.
Simply, a proof of the output of Smtlink is a proof of the original conjecture.

Smtlink is a partial function because it may fail.
For instance, a goal may contain functions that operate over types unknown to Smtlink, contain free variables whose types cannot be inferred, or trigger a rewrite loop that violates the \texttt{rewrite-stack-limit}, aborting the proof attempt.

Figure \ref{fig:smtlink3} is a flowchart showing the pathway a proof goal takes through Smtlink 3.
Each subsection corresponds to a different class of transformation and their relevant correctness condition.

\subsection{Type inference}
\label{sec:design:type-inference}

Smtlink 3 uses type inference to inform the process of transforming an \textsc{acl2} proof goal to well-typed query in \textsc{smt-lib}, even for goals that lack explicit type hypotheses, such as those that follow fixtype discipline \cite{Swords:2015}.
Such theorems would fail under Smtlink 2.0, which requires explicit type hypotheses.
While both \textsc{acl2} and \textsc{smt-lib} describe objects in first-order logic, their typing disciplines differ: the former is dynamically-typed where all functions effectively operate over a single universe, and the latter is a statically-typed, many-sorted logic where typing judgements are required for every constant and function.
Typing information is often encoded as a hypothesis for a term of interest.
This is common in \textsc{acl2} where type hypotheses can help with proofs by constraining variables to a subset of the logical universe, for example, by restricting the arguments of a function to the integers.

\begin{lstlisting}
(implies (and (integerp x)
              (integerp y))
         (foo x y))
\end{lstlisting}

Correctness conditions for type inference clause processors are couched with a separate type correctness hypothesis.
The generic type inference clause processor is now a function over \emph{pairs} of \textsc{acl2} terms: $(t_1, t_2) \in T_{ACL2} \times T_{ACL2}$, for the type correctness hypothesis in the first and the original proof goal in the second.
For a new goal entering Smtlink, the first element of the pair is the trivial type judgement \texttt{T}, for true.
We can prove that a type inference clause processor is validity-preserving if the original type judgement \emph{implies} the new type judgement, and the original goal \emph{is implied} by the new goal.
\begin{nalign}
  &\forall t_{orig}, g_{orig}  \in T_{ACL2}.\\
  & \qquad S(t_{orig}, g_{orig}) = (t_{new}, g_{new}). (t_{orig} \implies t_{new}) \land (g_{new} \implies g_{orig}).
\end{nalign}
For example, it would be invalid to transform a typing judgement \texttt{(integerp x)} in the example above to \texttt{(evenp x)} the even integers, because that over-constrains the new problem, \ie a proof of the new problem is not necessarily a proof of the original.

Common idioms in \textsc{acl2} omit some or all of the type hypotheses needed for translation to \textsc{smt-lib}.
For example when using a type-fixing discipline such as \textsc{fty} \cite{Swords:2015},
all functions may have congruences over the fixing functions for their arguments,
and it suffices to prove the theorem assuming that all free variables are of their ``correct'' types.
Smtlink 3 provides two mechanisms to support such type-terse formulations of theorems.
As elaborated in Section~\ref{sec:implementation.bottom-up},
type inference in Smtlink 3 is implemented using the \textsc{acl2} rewriter.
Continuing the previous example, given a goal
\begin{lstlisting}
(implies (and (integerp y)
	      (= x (* 2 y)))
         (foo x y))
\end{lstlisting}
Smtlink 3 will infer that \texttt{x} satisfies \texttt{integerp} and \texttt{evenp} even though
their are no explicit hypotheses for these type judgements.
In the case that the type inference stage cannot infer an ``obvious'' type, the user may add it
using a \texttt{:hypothesize} hint that adds the hypothesis for generating \textsc{smt-lib} code
and will produce an additional subgoal to prove that the negation of the goal implies the added
hypothesis.

\subsection{Term rewriting}
\label{sec:rewrite-correct}

Due to restrictions on the use of the \texttt{rewrite\$} interface from logic mode functions, which include clause processors, we need to treat rewritten terms as untrusted hints.
Our correctness condition depends on proving that, assuming the input type correctness condition, the new goal expression $g_{rewrite}$ is equivalent to the original $g_{orig}$.
\begin{nalign}
  &\forall t_{orig}, g_{orig}, g_{rewrite}  \in T_{ACL2}.\\
  & \qquad (t_{orig} \implies (g_{orig} \equiv g_{rewrite})) \implies g_{rewrite} \implies g_{orig}.
\end{nalign}

\subsection{Type extraction}

When a proof goal reaches the end of the chain of verified clause processors, its variable and function types have been inferred and it has been through the translation step at least once.
To successfully translate a goal into a valid \textsc{smt-lib} query, the functions within must be monomorphic, and variable judgements must be unambiguous. These properties determine the subset $T_{SMT} \subset T_{ACL2}$ introduced at the beginning of the section.

Notice that the type correctness hypothesis exists to communicate typing information between clause processors, to enable rewrite rules to transform terms, and to communicate the final judgement of variables and functions for translation to \textsc{smt-lib}, but logically speaking, in the \textsc{acl2} world, they are superfluous to the validity of the goal itself.
The final step, translating the goal expression into a \textsc{smt-lib} query, requires an unconditional \ie path-condition-free type correctness hypothesis that provides a unambiguous, consistent type judgement to every function and variable in the goal.
The final correctness condition reflects the assertion that the unconditional type correctness hypothesis $t_{uncond}$ does not over-constrain the simplified goal expression $g_{smt}$.

\begin{nalign}
  &\forall t_{uncond}, g_{orig}, g_{smt}  \in T_{ACL2}.\\
  & \qquad (t_{uncond} \implies g_{smt}) \implies g_{orig}
\end{nalign}

\section{Implementation and application}\label{sec:implementation}

Smtlink 3 is implemented in 6 clause processors; all but the last are verified.
The first two carry out type inference and type fixing.
Term rewriting comes next; if the term changes, it is re-processed again until the proof goal is normalized.
Once this is complete, Smtlink extracts unconditional type judgements for the goal and simplifies the goal expression.
Finally, the trusted clause processor translates judgements and the goal into a \textsc{smt-lib} script, then executes the \textsc{smt} solver.

Our running example is simple system of nonlinear inequalities from the Smtlink 2.0 paper \cite{Peng:2015:2}.
\begin{nalign}
  \label{eq:nonlin-ineq}
  \forall x \in \mathbb{R}, \forall y \in \mathbb{R}. & \frac{9x^2}{8} + y^2 \le 1 \\
  &\land x^2 - y^2 \le 1 \\
  &\implies y < 3 \left( x - \frac{17}{8} \right)^2 - 3
\end{nalign}
\begin{figure}[h]
  \centering
  \includegraphics[width=0.24\columnwidth]{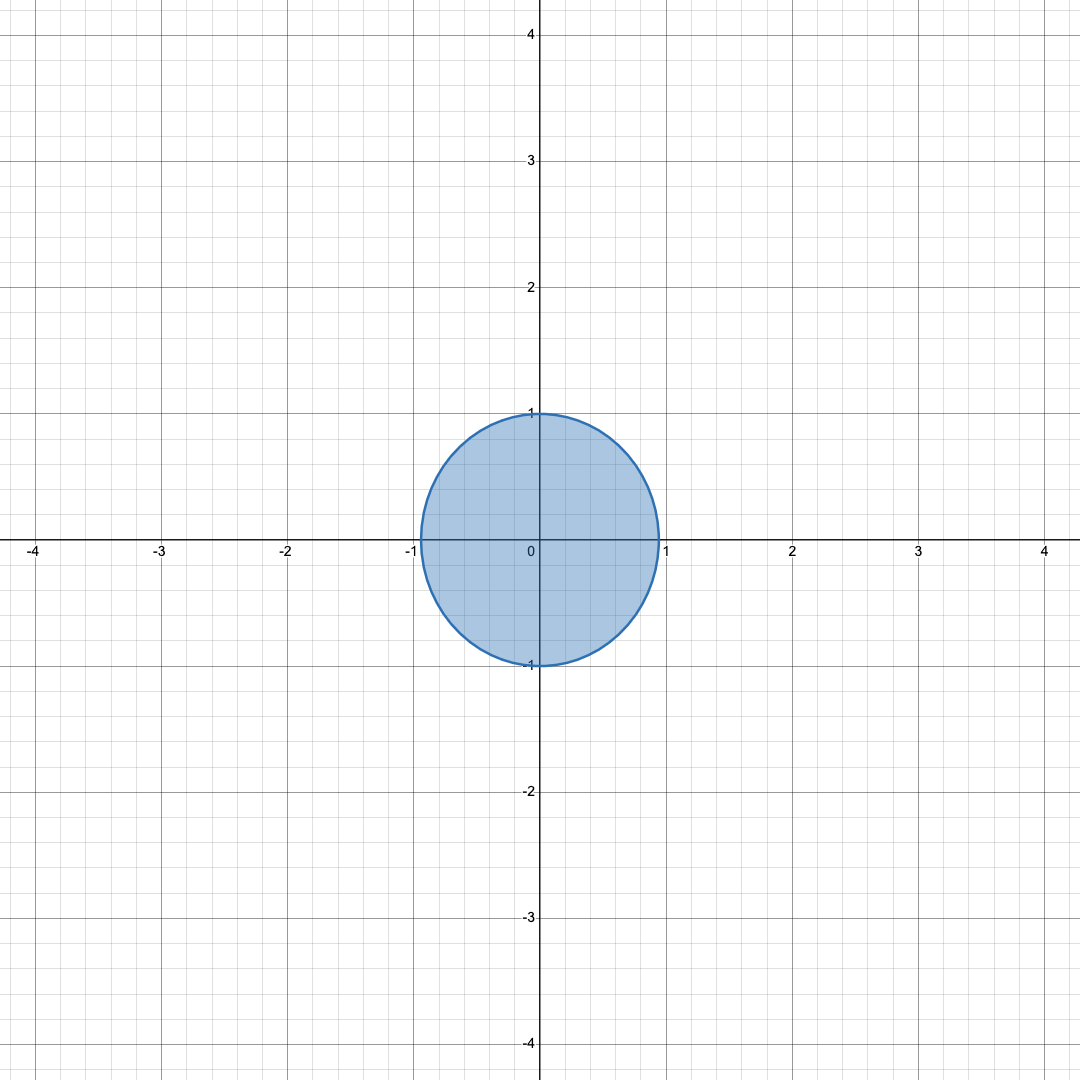}
  \includegraphics[width=0.24\columnwidth]{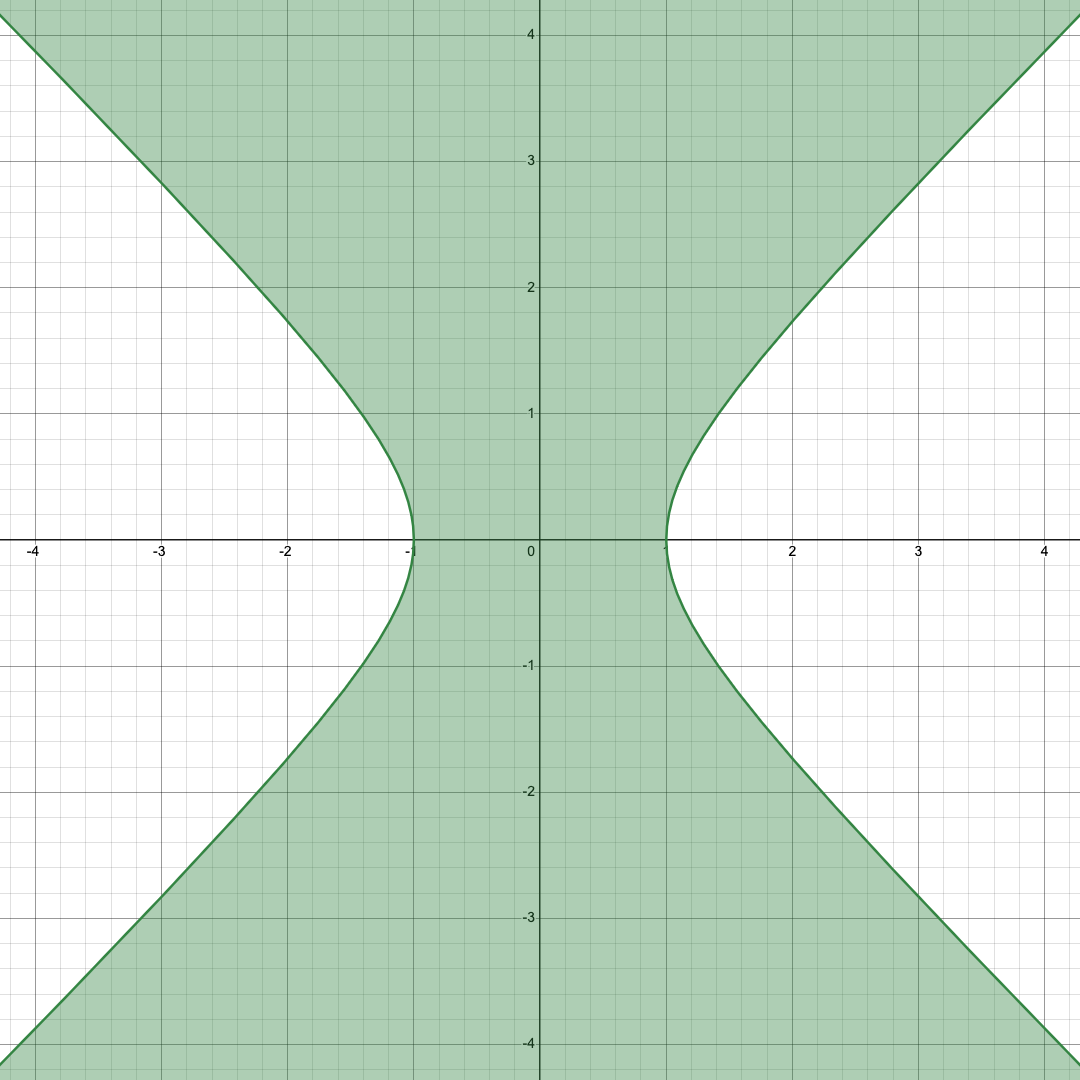}
  \includegraphics[width=0.24\columnwidth]{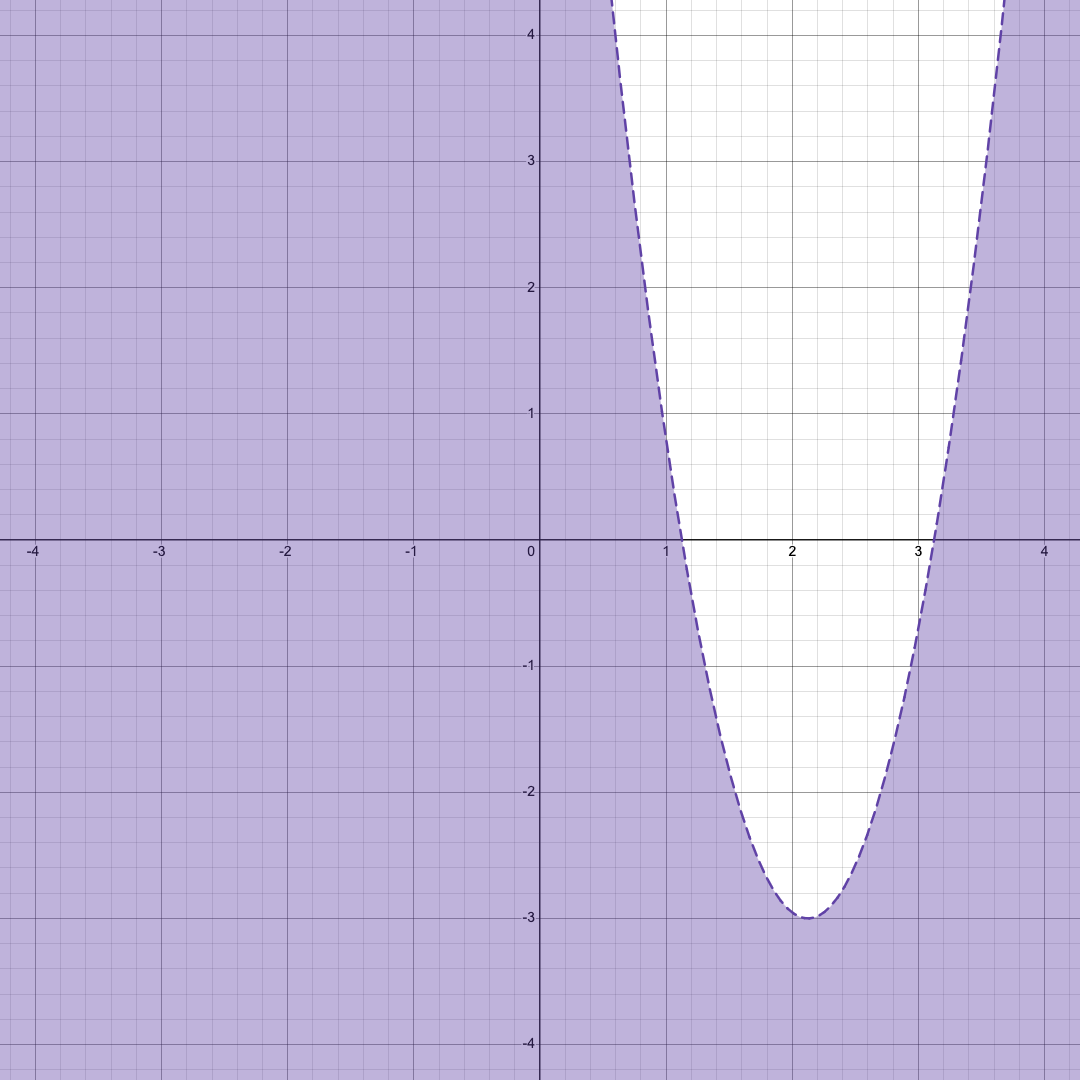}
  \includegraphics[width=0.24\columnwidth]{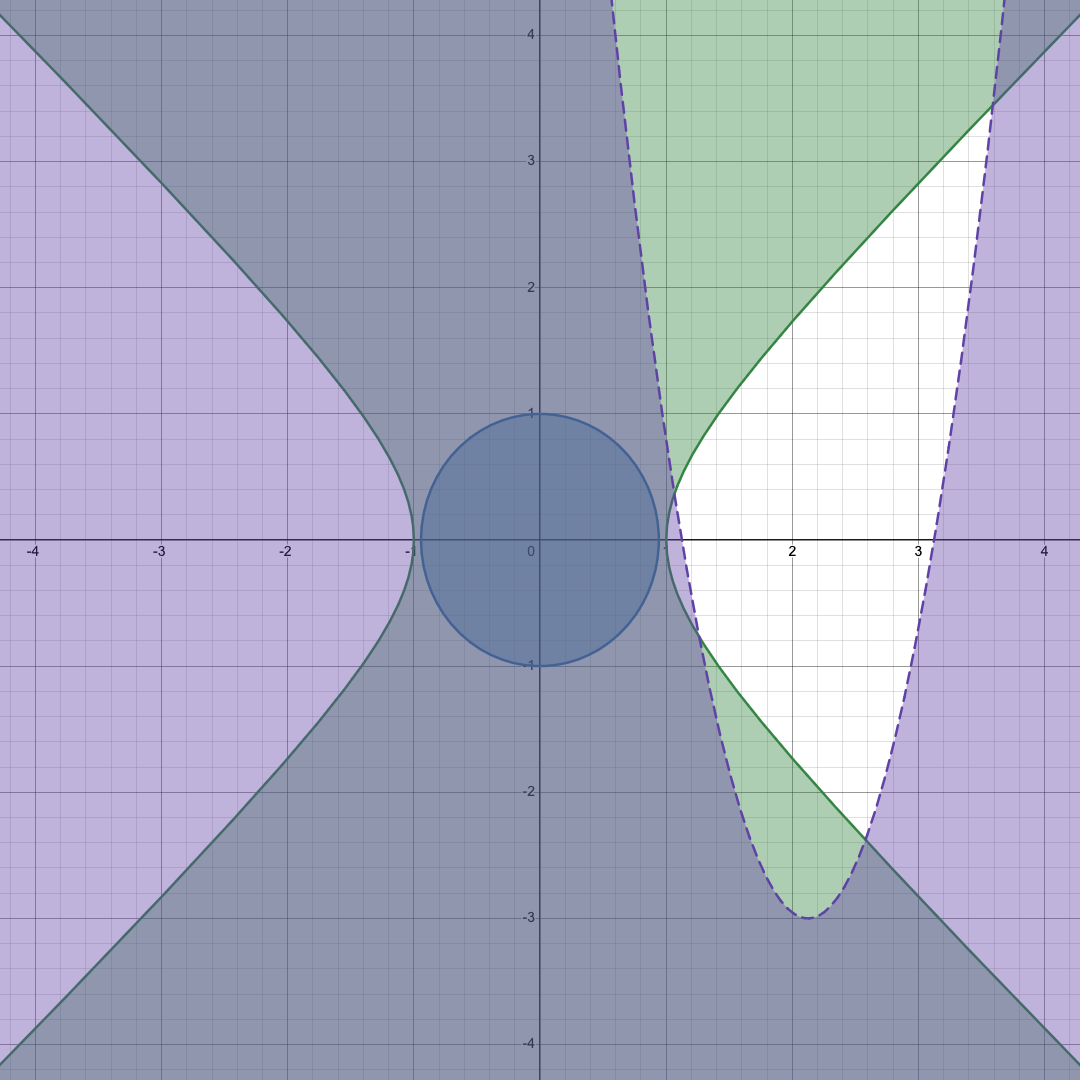}
  \caption{A system of three nonlinear inequalities, separately and together: An ovaloid region bounded by $\frac{9x^2}{8} + y^2 \le 1$ in blue, a hyperbolic region bounded by $x^2 - y^2 \le 1$ in green, and the region below the parabola  $y < 3 (x - \frac{17}{8})^2 - 3$ in purple. Note that the first two inequalities imply the third.}
  \label{fig:nonlin-ineq}
\end{figure}
This formula is illustrated in Figure \ref{fig:nonlin-ineq} and expressed as a \texttt{defthm} event, with the hints elided.
\begin{lstlisting}
(defthm poly-ineq-example
  (implies (and (real/rationalp x)
                (real/rationalp y)
                (<= (+ (* (/ 9 8) x x) (* y y)) 1)
                (<= (x^2-y^2 x y) 1))
           (< y
              (- (* 3 (- x (/ 17 8)) (- x (/ 17 8)))
                 3)))
  :hints (("Goal''" :smtlink ...)))
\end{lstlisting}

\subsection{A note on using \texttt{rewrite\$} from a clause processor}

Smtlink 3 uses the \texttt{rewrite\$} function to call the rewriter.
Unfortunately, clause processors cannot contain \emph{program mode} functions that traffic in state, such as \texttt{rewrite\$}.
Instead, we install a computed hint that only fires before the clause processor of interest.
The computed hint, itself a program mode function, calls \texttt{rewrite\$} and passes the rewritten term as a hint to the next clause processor.
As noted in subsection \ref{sec:rewrite-correct}, to preserve soundness, the clause processor generates a proof subgoal to validate the rewritten term it was given.

\subsection{Type inference}
\label{sec:implementation.bottom-up}

Type-inference is performed by a computed hint and a clause processor.
The computed hint uses \texttt{rewrite\$} to obtain type judgements for the clause and each of its subterms.
Following the conventions of the \textsc{acl2} waterfall, Smtlink 3 performs type inference separately for each disjunct of the clause under the hypothesis that the all of the other disjuncts are
equivalent to \texttt{nil}.
This improves execution efficiency and ensures that type inference in Smtlink 3 does not depend on the ordering of the hypotheses.
For each (sub-)term, \texttt{x}, of the disjunct, the computed hint generates an expression of the following form.
\begin{lstlisting}
(implies x.path-cond
         (and (ti-equal (hide (cdr (cons x.id (type-recognizer-1 x))))
                        (type-recognizer-1 x))
              (ti-equal (hide (cdr (cons x.id (type-recognizer-2 x))))
                        (type-recognizer-3 x))
              $\ldots$))
\end{lstlisting}
The basic idea is to pair a hidden application of each \texttt{(type-recognizer-i x)} with an application
that can be exposed to \texttt{rewrite\$}.  If the exposed application rewrites to \texttt{t},
then we infer that the type judgement holds.
The terms are written so that if we had a metaextract-like theorem that showed\\
\rule{2em}{0ex}\texttt{(equal (ev (rewrite\$ x)) (ev x))}\\
then we could prove the correctness of the type judgements.
Briefly,
\begin{description}
  \item{\texttt{x.pathcond}} is the context given by all enclosing \texttt{if} expressions controlling this expression.
  \item{\texttt{x.id}} a unique integer tag for each (sub-)term of the clause.
  \item{\texttt{type-recognizer-i}:} we generate a test for each type-recognizer specified
    in the Smtlink hint\footnote{Creating tests for the cross-product of sub-terms and recognizers
    may create a performance bottleneck.  We will explore performance optimization when we have
    more usage data.}
\end{description}
The computed hint specifies that the type inference clause processor should be used
and adds the expression returned by \texttt{rewrite\$} to the hint for the clause-processor.

The type inference clause processor creates a ``typed-term'' that pairs each
(sub-term) of the goal with its type-judgements from the clause-processor hint and returns two clauses:
\begin{enumerate}
  \item A clause that bundles the typed-term with the original clause for use by the next clause processor.
  \item A clause that asserts that the type-annotations are correct.
    This effectively asks \textsc{acl2} to verify the result from \texttt{rewrite\$}.
\end{enumerate}

\subsection{Type fixing}
The type-fixing clause processor chooses a ``\textsc{smt} judgement''
from the possible judgements inferred by the type inference phase, corresponding to a type that is either directly expressible in \textsc{smt-lib}, or one that can be rewritten to one directly expressible.
For example, the literal constant \texttt{3} satisfies not just \texttt{INTEGERP}, but all of its \emph{supertypes}, including \texttt{RATIONALP} and \texttt{ACL2-NUMBERP}, which includes the complex numbers.
Top-down selects a single judgement at each node, and for function call nodes, propagates a selection downwards, informed by typing rules gleaned from the environment using the \textsc{acl2} meta-extract facility.
If \texttt{3} was the argument of \texttt{binary-+} in \texttt{(binary-+ 3 2)}, and top-down had chosen to propagate down an \texttt{INTEGERP} judgement at \texttt{binary-+}, then both \texttt{3} and \texttt{2} would receive \texttt{INTEGERP} judgements to keep the judgements consistent, since there is no theorem in our world that allows us to infer an integer from the sum of two arbitrary rationals. Therefore, the node for \texttt{3} would look like the following, where the chosen judgement occupies the \texttt{SMT-JUDGEMENTS} field.
\begin{lstlisting}
(SMT::JUDGEMENTS (INTEGERP SMT::X) (RATIONALP SMT::X))
(SMT::SMT-JUDGEMENTS (INTEGERP SMT::X))
(SMT::GUTS :QUOTE 3)
\end{lstlisting}

One invariant of a typed term is that \texttt{SMT-JUDGEMENTS} is a subset of \texttt{JUDGEMENTS}.
Both judgements and smt-judgements are modelled with ordered sets \cite{Davis:2004}, whose theory includes theorems about subset relations that helped with the clause processor proof.

\subsection{Term rewriting}

Our use of the rewriter to transform terms comes from the insight that if a theorem shows that some \textsc{smt} theory function simulates an \textsc{acl2} function, then that rule can be used to rewrite \textsc{acl2} terms to \textsc{smt} terms.
For example, here is an encapsulation that constrains a clique of functions representing the \textsc{smt} real theory, noting that subtraction and division are macros for unary negation with addition and unary reciprocation with multiplication.
\begin{lstlisting}
(encapsulate
    (((rational-+ * *) => *)
     ((rational-- *) => *)
     ((rational-* * *) => *)
     ((rational-/ *) => *)
     ((rational-< * *) => *))

  (local
    (defun rational-+ (x y)
      (binary-+ x y)))
  $\ldots$
  (local
    (defun rational-< (x y)
      (< x y)))

  (defthm return-of-rational-+
    (implies (and (rationalp x)
                  (rationalp y))
             (rationalp (rational-+ x y))))
  $\ldots$
  (defthm return-of-rational-<
    (implies (and (rationalp x)
                  (rationalp y))
             (booleanp (rational-< x y))))

  (defthmd specialize-binary-rational-operators
    (implies (and (rationalp x)
                  (rationalp y))
             (and (equal (binary-+ x y)
                         (rational-+ x y))
                  (equal (binary-* x y)
                         (rational-* x y))
                  (equal (< x y)
                         (rational-< x y)))))
  $\ldots$
  (defthmd specialize-unary-rational-/
    (implies (and (rationalp x)
                  (not (= x 0)))
             (equal (unary-/ x)
                    (rational-/ x)))))
\end{lstlisting}

This encapsulation has three goals: first, it introduces fresh function symbols to represent an \textsc{smt} theory.
Second, it establishes typing constraints useful for inferring types over \textsc{smt} expressions.
Finally, it establishes rewrite rules, disabled by default, that allow us to specialize \textsc{acl2} arithmetic functions to their singly-typed \textsc{smt} counterparts, and enumerates preconditions.
In the case of the unary reciprocal function \texttt{unary-/}, we can rewrite it to \texttt{rational-/} only if we can show that the argument is a \emph{non-zero} rational number.
The non-zero constraint stems from differences between the \textsc{acl2} and \textsc{smt-lib} semantics, where \textsc{acl2} \texttt{(unary-/ 0)} is \texttt{0} but \textsc{smt-lib} \texttt{(rational-/ 0)} is an unspecified rational number.

The Smtlink hint interface takes a \texttt{:translation-theory} keyword argument that takes a standard \textsc{acl2} \texttt{:in-theory} hint.
In this case, the hint enables the specialization theorems that let us rewrite generic numeric functions into rational functions.
\begin{lstlisting}
(defthm poly-ineq-example
  (implies (and (real/rationalp x)
                (real/rationalp y)
                (<= (+ (* (/ 9 8) x x) (* y y)) 1)
                (<= (x^2-y^2 x y) 1))
           (< y
              (- (* 3 (- x (/ 17 8)) (- x (/ 17 8)))
                 3)))
  :hints (("Goal''" :smtlink
                  (:translation-theory
                   (union-theories
                     (theory 'minimal-theory)
                     '(smt::return-of-rational-+
                       smt::return-of-rational--
                       smt::return-of-rational-*
                       smt::return-of-rational-/
                       smt::return-of-rational-<
                       smt::specialize-binary-rational-operators
                       smt::specialize-unary-rational-
                       smt::specialize-unary-rational-/))))))
\end{lstlisting}

Within this constrained theory, the rewriter is able to specialize the arithmetic operators to their \textsc{smt} counterparts, using the correctness hypotheses from type inference.
\begin{lstlisting}
(IF
 (RATIONALP X)
 (IF
  (RATIONALP Y)
  (IF
   (IF
    (SMT::RATIONAL-< '1
                     (SMT::RATIONAL-+ (SMT::RATIONAL-* '9/8
                                                       (SMT::RATIONAL-* X X))
                                      (SMT::RATIONAL-* Y Y)))
    'NIL
    (IF (SMT::RATIONAL-<
             '1
             (SMT::RATIONAL-+ (SMT::RATIONAL-* X X)
                              (SMT::RATIONAL-- (SMT::RATIONAL-* Y Y))))
        'NIL
      'T))
   (SMT::RATIONAL-<
        Y
        (SMT::RATIONAL-+
             '-3
             (SMT::RATIONAL-* '3
                              (SMT::RATIONAL-* (SMT::RATIONAL-+ X '-17/8)
                                               (SMT::RATIONAL-+ X '-17/8)))))
   'T)
  'T)
 'T)
\end{lstlisting}

If the rewriter were able to change the term, then the typing information and path conditions in the correctness conditions could refer to functions and variables that no longer exist.
To re-infer proper typing judgements, we re-introduce the new goal through function expansion and the remainder of the frontend, before trying to rewrite again.
If the rewriter returns an unmodified term, then we consider the term fully transformed and pass it along to type extraction.
We note that this admits rewrite cycles, if the translation theory admits them.

\subsection{Type extraction and term simplification}

At this point in the pipeline, the types in the goal should be in the target \textsc{smt} logic.
Before we write a \textsc{smt-lib} form, we need to extract all variable and function judgements.
We require typing judgements that apply unconditionally across the entire term, \eg a formula cannot re-use the same variable and give it different types according to some condition, because \textsc{smt-lib} is a static, monomophically typed language.
Type extraction works by walking the typed term and gathering up all the variable and function judgements into a \texttt{smt-judgement} form.
\begin{lstlisting}
'((SMT::VARS ((SMT::NAME . X)
              (SMT::JUDGEMENT . RATIONALP))
             ((SMT::NAME . Y)
              (SMT::JUDGEMENT . RATIONALP)))
  (SMT::FNS ((SMT::NAME . SMT::RATIONAL-*)
             (SMT::DOMAIN RATIONALP RATIONALP)
             (SMT::RANGE . RATIONALP))
            ((SMT::NAME . SMT::RATIONAL-+)
             (SMT::DOMAIN RATIONALP RATIONALP)
             (SMT::RANGE . RATIONALP))
            ((SMT::NAME . SMT::RATIONAL--)
             (SMT::DOMAIN RATIONALP)
             (SMT::RANGE . RATIONALP))
            ((SMT::NAME . SMT::RATIONAL-<)
             (SMT::DOMAIN RATIONALP RATIONALP)
             (SMT::RANGE . BOOLEANP))
            ((SMT::NAME . RATIONALP)
             (SMT::DOMAIN ACL2::ANY-P$\mathttdollar$INLINE)
             (SMT::RANGE . BOOLEANP)))))
\end{lstlisting}

After extraction, ambiguous judgements can be detected and reported to the user.
A smt-judgement can be interpreted with \texttt{smt-judgement->expr} to an \texttt{IF}-encoded conjunction of variable judgements and function judgements.
\begin{lstlisting}
(IF (IF (RATIONALP X)
        (IF (RATIONALP Y) 'T 'NIL)
      'NIL)
    (IF (IF (IF (RATIONALP SMT::X2)
                (IF (RATIONALP SMT::X1) 'T 'NIL)
              'NIL)
            (IF (RATIONALP (SMT::RATIONAL-* SMT::X2 SMT::X1))
                'T
              'NIL)
          'T)
        (IF (IF (IF (RATIONALP SMT::X2)
                    (IF (RATIONALP SMT::X1) 'T 'NIL)
                  'NIL)
                (IF (RATIONALP (SMT::RATIONAL-+ SMT::X2 SMT::X1))
                    'T
                  'NIL)
              'T)
            $\ldots$
          'NIL)
      'NIL)
  'NIL)
\end{lstlisting}

This \texttt{IF} form is rather busy, but it is one conjunct of judgements equivalent to the following term.
\begin{lstlisting}
(AND (RATIONALP X)
     (RATIONALP Y)
     (IMPLIES (AND (RATIONALP SMT::X2)
                   (RATIONALP SMT::X1))
              (RATIONALP (SMT::RATIONAL-* SMT::X2 SMT::X1)))
     $\ldots$
     )
\end{lstlisting}

The last transformation simplifies the goal by erasing type recognizers such as \texttt{RATIONALP}.
We achieve this by applying the rewriter to the goal expression with the smt judgement hypothesis, yielding the following  fully-translated term.
\begin{lstlisting}
(IF
    (IF (RATIONAL-< '1
                    (RATIONAL-+ (RATIONAL-* '9/8 (RATIONAL-* X X))
                                (RATIONAL-* Y Y)))
        'NIL
      (IF (RATIONAL-< '1
                      (RATIONAL-+ (RATIONAL-* X X)
                                  (RATIONAL-- (RATIONAL-* Y Y))))
          'NIL
        'T))
    (RATIONAL-< Y
                (RATIONAL-+ '-3
                            (RATIONAL-* '3
                                        (RATIONAL-* (RATIONAL-+ X '-17/8)
                                                    (RATIONAL-+ X '-17/8)))))
  'T)
\end{lstlisting}

\subsection{Translation to \textsc{smt-lib}}

The final, trusted clause processor is responsible for translating the smt-judgement into a sequence of \textsc{smt-lib} declarations.
\begin{lstlisting}
((|set-logic| AUFNIRA)
 (|declare-sort| ANY-P$\mathdollar$INLINE 0)
 (|declare-fun| RATIONALP (ANY-P$\mathdollar$INLINE) |Bool|)
 (|declare-const| X |Real|)
 (|declare-const| Y |Real|)
\end{lstlisting}
Note the vestigial declarations: the \texttt{RATIONALP} and \texttt{ANY-P} type recognizers no longer occur in the goal; they were pruned away in the last simplification pass.
The second translation turns the goal expression into an assertion of its negation.
\begin{lstlisting}
(|assert| (|not| (|ite| (|ite| (< 1 (+ (* (/ 9 8) (* X X)) (* Y Y)))
                               |false|
                               (|ite| (< 1 (+ (* X X) (- (* Y Y))))
                                      |false| |true|))
                        (< Y
                           (+ (- 3)
                              (* 3
                                 (* (+ X (/ (- 17) 8))
                                    (+ X (/ (- 17) 8))))))
                        |true|)))
(|check-sat|)
\end{lstlisting}
The \textsc{z3} prover quickly determines that the negation of the goal is unsatisfiable, \textsc{acl2} proves the side conditions generated during term rewriting and type extraction, and the proof is done.
If the solver returned sat or an unknown result, the clause processor returns the empty clause, causing the proof to fail.

\subsection{Term rewriting beyond function specialization}
\label{sec:array-support}

So far we have discussed transformations that replace particular function symbols in place.
In the example above, transforming an arithmetic expression from polymorphic functions to monomorphic functions in a single bottom-up sweep shows how function specialization is a good fit for the \textsc{acl2} rewriter.
Here, we discuss an additional strategy we call \emph{indirect term rewriting}, where the rules of the translation theory rewrite terms in a top-down fashion.
Our example covers the partial translation from \textsc{acl2} associative lists to the \textsc{smt-lib} theory of functional arrays with extensionality.

This technique is motivated by the observation that even if a \textsc{smt-lib} theory is insufficient to model an entire \textsc{acl2} (sub-)theory, a simulation is possible for a subset of terms.
For example, \textsc{acl2} associative lists, or alists, are an algebraic datatype with two constructors: \texttt{nil} and nested \texttt{acons} pairs, and one destructor, \texttt{assoc}.
They are widely used as mapping structures, \eg from keywords to values, or for modelling state, such as a random-access memory.
Similarly, \textsc{smt-lib} functional arrays also axiomatize maps from keys to values via \texttt{store} and \texttt{select} functions, but have a much weaker theory, \eg \texttt{assoc} will return \texttt{nil} by default for absent keys, whereas the behaviour of \texttt{select} is only constrained to return a value in the range of the function\footnote{
Some solvers, like \textsc{z3} extend the theory of arrays to include ``constant arrays'', which can be used to model default behaviour.}.

Furthermore, because alists are just Lisp \texttt{cons} structures, their \textsc{api} admits richer interactions.
For example, we can recurse over the structure of an alist to examine all mappings and even ``look back in time'' at previous mappings, because alists are non-destructive, functional structures.
Constructing a valid translation theory for these richer interactions requires building complex array structures; this reflects the fact that an alist captures more information than an axiomatic functional array.
Nevertheless, if an alist expression restricts itself to \texttt{assoc} and \texttt{acons} functions, where the topmost alist function is an \texttt{assoc}, it is a straightforward matter to construct a valid translation theory to arrays.

For this example, the user constructs a simple theory of type alists and arrays within \textsc{acl2}and arrays within \textsc{acl2} and a translation theory that rewrites \texttt{assoc} terms from the top down, incrementally transforming the alist subtrees into array subtrees.
This theory is expressed as a set of rewrite rules that are made available to the term replacement clause processor.
For a given alist from the integers to symbols, the rewrite rule for \texttt{assoc} is as follows.
\begin{lstlisting}
(defthmd int-sym-top-down-translation-of-assoc-equal
    (implies (int-sym-alist-p al)
             (equal (assoc-equal k al)
                    (int-sym-array-select (int-sym-array-from-al al)
                                          k))))
\end{lstlisting}
Note that the rule wraps the alist subexpression with a lifting function, \texttt{int-sym-array-from-al}.
We then introduce a lifting rule for lifting \texttt{cons} terms.
\begin{lstlisting}
(defthmd int-sym-top-down-translation-of-acons
    (implies (and (integerp k)
                  (symbolp v))
             (equal (int-sym-array-from-al (cons (cons k v) al))
                    (int-sym-array-store (int-sym-array-from-al al)
                                         k
                                         (cons k v)))))
\end{lstlisting}
Note also that our translation theory lacks a rule for translating \emph{terminals}.
This is to say that, given the following alist goal,
\begin{lstlisting}
(implies (and (integerp k1)
              (integerp k2)
              (symbolp v1)
              (symbolp v2)
              (int-sym-alist-p al))
         (equal (assoc-equal k1
                             (cons (cons k1 v1)
                                   (cons (cons k2 v2) al)))
                (cons k1 v1)))
\end{lstlisting}
our translation theory will converge on the following term.
\begin{lstlisting}
(implies (and (integerp k1)
              (integerp k2)
              (symbolp v1)
              (symbolp v2)
              (int-sym-alist-p al))
	 (equal (int-sym-array-select
		 (int-sym-array-store
                  (int-sym-array-store (int-sym-array-from-al al)
                                            k2 (cons k2 v2))
                  k1 (cons k1 v1))
		 k1)
		(cons k1 v1)))
\end{lstlisting}
Our final translation to \textsc{smt-lib} declares both the alist types and lifting function as uninterpreted, in lieu of introducing a fresh array constant.
Smtlink 3 processes and proves the goal above automatically.
This translation of of \textsc{acl2} alists to \textsc{smt-lib} arrays is not hard-coded into Smtlink 3 but is effected by the user providing a suitable set of rewrite rules.

\section{Discussion/future work}

In this section we compare Smtlink 3 with its predecessor, and discuss future work.

\subsection{Features compared to Smtlink 2.0}

Smtlink 3 targets the \textsc{aufnira} ``Closed formulas built over arbitrary expansions of the Reals\_Ints and ArraysEx signatures with free sort and function symbols'' \cite{SMT-LIB:AUFNIRA} \textsc{smt-lib} logic, as opposed to the default ``autodetect'' \textsc{z3} logic targeted by Smtlink 2.0, where the solver tries to match the logic to the query.
In both cases, the basic functions are the same: the boolean core with equality plus integer/real arithmetic.
Neither Smtlink 2.0 or 3 support quantification.

Smtlink 2.0 has minimal, hardcoded support for \textsc{z3} arrays, while Smtlink 3.0 can handle arbitrary arrays, given a translation theory as shown in Section \ref{sec:array-support}.
Smtlink 2 supports \textsc{fty} types and reporting counterexample models from the solver, two features that Smtlink 3 lacks.
We discuss these omissions in Section \ref{sec:future-work}.
Finally, Smtlink 3 adds verified type inference and term rewriting for non-trivial translations; as described in Section \ref{sec:design:type-inference}, features like type inference make Smtlink applicable to a wider range of theorems, such as those that follow fixtype discipline and lack explicit type hypotheses.

\subsection{Reduction in the trusted computing base}

A primary goal of Smtlink 3 is a reduction in the trusted computing base, including the elimination of Python as a runtime requirement.
The trusted clause processor in Smtlink 3 occupies 459 lines of \textsc{acl2}, which is a 81\% reduction from Smtlink 2.0 in \textsc{acl2}/Lisp terms.
If the 555 lines of Python are included, the reduction is 84\%.
Approximately half of the trusted code base in Smtlink 2.0 forms the \textsc{acl2} to \text{z3} Python translator, whereas in Smtlink 3, the bulk of translation is done before entering the trusted clause processor.
We do not expect major expansions of the trusted computing base for future work, such as \textsc{fty}, counterexample, or additional theory support.

\subsection{Overhead of type inference and term rewriting}

The example at the beginning of Section \ref{sec:implementation} was taken from the Smtlink 2.0 \cite{Peng:2018} paper, which allows us to compare relative performance, in terms of real time and prover steps.
Smtlink 2.0 took 0.06 seconds of wall-clock time and 1383 steps to prove the theorem on an Apple \textsc{m5} with \textsc{acl2} 8.7 on Steel Bank Common Lisp 2.6.9 with \textsc{z3} 5.3.1.
Initially, Smtlink 3 took 0.18 seconds and 32,688 steps.
Much of this is due to the 3.2$\times$ increase in the subgoals generated: Smtlink 2.0 at 20 and Smtlink 3 at 64.
For Smtlink 3, proving the type inference side condition alone took over 30 subgoals.
We expected some overhead recertifying the output of the rewriter, but not to this degree.

We theorized the additional proof complexity was due to an earlier design decision to operate over \emph{monolithic} goals.
Normally during preprocessing, the prover transforms a goal containing a conjunction of hypotheses and a conclusion such as \texttt{(IMPLIES (AND (INTEGERP X) (INTEGERP Y)) (INTEGERP (+ X Y)))} into a list of discrete terms representing a clause of disjuncts: \texttt{(LIST (NOT (INTEGERP X)) (NOT (INTEGERP Y)) (INTEGERP (+ X Y)))} noting that $p \implies q \equiv \neg p \lor q$.
This allows the prover to simplify each clause member separately while assuming that the other disjuncts in the clause are false.
For example, when considering \texttt{(NOT (INTEGERP X))}, we can assume the falsity of the other disjuncts, \eg \texttt{(INTEGERP Y)} and \texttt{(NOT (INTEGERP (+ X Y)))}.
When Smtlink 2.0 starts on a proof goal, it transforms the clause back into a monolithic disjunction, internally represented as a nested \texttt{IF} expression: \texttt{(IF (NOT (INTEGERP X)) 'T (IF (NOT (INTEGERP Y)) 'T (INTEGERP (+ X Y))) 'NIL)}.
When type inference operates over a conditional expression, it has to account for path conditions, which requires case-splitting, increasing the number of subgoals.
Monolithic goals also have the downside of \emph{fixing} an evaluation order for hypotheses, making the goal order-dependent, which is one reason that Smtlink 2.0 used heuristics to reorder hypotheses.

We removed the monolithic clause treatment, and Smtlink now processes clauses in the conventional fashion: each disjunct separately, assuming that the other members of the clause are false.
This makes Smtlink \emph{order-agnostic} with regards to hypotheses, and no longer requires heuristics to reorder them.
This change has the side benefit of simplifying side conditions: for the same example, order-agnostic Smtlink 3 takes 0.09 seconds and 10673 steps over 33 subgoals, four of which proved the type inference side condition.
We should note that matching the Smtlink 2 baseline is not the goal: type inference and verified translation are non-trivial tasks.

\subsection{Future work}
\label{sec:future-work}

Two long-term goals for Smtlink are extensibility and improving the user interface.

\subsubsection{Extensibility}

Smtlink 3 does not currently support translation of \textsc{fty} types.
Given the extensive amount of metadata about type definitions in the \textsc{fty} tables, it appears straightforward for Smtlink in future to infer their existence in a goal and construct corresponding \textsc{smt-lib} datatype definitions, in a similar way to how it constructs uninterpreted function declarations.
This should not expand the trusted computing base.

We plan to add support for more theories, such as bitvectors and strings, to make Smtlink more useful for systems verification.
Part of this goes with detaching the \textsc{smt-lib} model from the trusted clause processor into a separate book, where standard \textsc{smt-lib} theories and logics can be formally described.

\subsubsection{Improving the user interface}

Smtlink 3 does not currently translate \textsc{smt} models back to \textsc{acl2}, but nothing in the execution model prevents us from reading or parsing a model from the solver.
An interesting approach would be to apply Smtlink's translation steps, but in the reverse direction, so instead of abstracting \textsc{acl2} terms to \textsc{smt-lib}, we \emph{refine} models back to \textsc{acl2}.

Smtlink 2.0 is configured via a combination of custom keyword hints and a \texttt{smt-hint} table.
These declarations specify all manner of hints, such as:
\begin{enumerate}
\item{The supported type recognizers, used by type inference to construct the typing judgement for the rewriter to simplify.}
\item{Returns theorems and their formals, used by meta-extraction during type-selection to push typing judgements down.}
\item{User hypotheses for Smtlink to attach to the \textsc{smt} query.}
\end{enumerate}
Our goal is to reduce the scope of Smtlink to handling translation, and move as much functionality back to the waterfall.
For instance, user hypotheses can be added using \texttt{:use} hints, and Smtlink will handle the clause without any special considerations.
Future work includes continuing to rationalize the interface, and automating as much of the population of metadata such as type recognizers and returns theorems as possible, to make interacting with Smtlink less cumbersome.

\section{Conclusion}

Smtlink is a book for integrating \textsc{smt} solvers into the \textsc{acl2} theorem prover.
One of the goals of Smtlink is proof automation, namely the automatic translation of idiomatic \textsc{acl2} goals into \textsc{smt} queries.
Building and verifying non-trivial transformations, namely, compilers, poses a substantial proof burden.
With Smtlink 3, we show a method for using the \textsc{acl2} rewriter to assist with type inference, function specialization, and simplification.
This not only simplifies Smtlink, but it allows users to provide translation theories from the corpus of \textsc{acl2} theorems that already exist.

This work has benefited greatly from Yan Peng's original work on Smtlink 2.0 \cite{Peng:2018} and exploration of type-inference for Smtlink \cite{Peng:2020}.
We acknowledge the support of the Natural Sciences and Engineering Research Council of Canada (\textsc{nserc}).

\bibliographystyle{eptcs}
\bibliography{biblio}
\end{document}